\documentclass[prd,twocolumn,showpacs,showkeys,superscriptaddress,nofootinbib,floatfix,10pt]{revtex4-2}

\usepackage{graphicx}
\usepackage{amsmath}
\usepackage{booktabs}
\usepackage{multirow}
\usepackage{siunitx}

\usepackage{ytableau}
\allowdisplaybreaks[4]
\newcommand{\ket}[1]{\lvert #1\rangle}

\newcommand{\braket}[2]{\langle #1\vert #2\rangle}

\usepackage[hidelinks]{hyperref} % 1. 先加载 hyperref 并隐藏边框
\usepackage{orcidlink}          % 2. 再加载 orcidlink
\hypersetup{                    % 3. 强制覆盖所有边框与颜色设置
    colorlinks=false,
    pdfborder={0 0 0},
    hidelinks
}

\begin{document}

\title{Investigation of compact singly heavy $qqqq\bar{Q}$ pentaquark systems via deep-neural-network-based variational Monte Carlo approach }
\author{Du Wang\,\orcidlink{0000-0002-1056-7559}}
\email{wangduphy@163.com}
\affiliation{College of Physics and Electronic Information, Nanchang Normal University, Nanchang 330032, Jiangxi, China}

\author{Yi Qiao}
\email{yiqiaophys@163.com}
\affiliation{College of Physics and Electronic Information, Nanchang Normal University, Nanchang 330032, Jiangxi, China}

\author{Bo Lan}
\email{lanbo@ncnu.edu.cn}
\affiliation{College of Physics and Electronic Information, Nanchang Normal University, Nanchang 330032, Jiangxi, China}

\author{Xiao-Ling Li\,\orcidlink{0000-0002-9296-061X}}
\email{LXLing0206@163.com}
\affiliation{College of Physics and Electronic Information, Nanchang Normal University, Nanchang 330032, Jiangxi, China}

% \date{September 2026}

\begin{abstract}
    We calculate the mass spectra of compact singly heavy pentaquarks $qqqq\bar Q$ ($q=u,d$; $Q=c,b$) in the nonrelativistic AL1 constituent quark model. We solve the five-body Schrödinger equation using variational Monte Carlo with a deep neural network parametrization of the spatial wave function. The calculated masses lie $261$–$662\,\mathrm{MeV}$ above the corresponding lowest allowed $S$-wave baryon–meson thresholds in the $qqqq\bar c$ sector and $264$–$560\,\mathrm{MeV}$ above those in the $qqqq\bar b$ sector. Thus, within this model, we find no bound states among the compact configurations considered. Configuration mixing is appreciable in the $I=1$ sector, with mixing angles reaching approximately $32^\circ$ for $qqqq\bar c$. The calculated root-mean-square radii indicate that the heavy antiquark lies within the light-quark distribution. The root-mean-square radii about the center of mass are approximately $0.6$–$0.7\,\mathrm{fm}$, consistent with a compact spatial structure.
\end{abstract}


\maketitle

\section{Introduction}

At the dawn of the quark model, Gell-Mann and Zweig already envisioned the possible existence of multiquark systems~\cite{Gell-Mann:1964ewy,Zweig:1964ruk}. Indeed, QCD, the fundamental theory of the strong interaction, permits color-singlet configurations beyond conventional mesons and baryons; tetraquarks, pentaquarks, and glueballs are therefore all allowed in principle. 
These early theoretical expectations spurred extensive experimental searches for such exotic states. 
Since 2003, the discoveries of $X(3872)$~\cite{Belle:2003nnu}, $T_{cc}^+(3875)$~\cite{LHCb:2021vvq}, $Z^\pm_c(3900)$~\cite{Belle:2013,BESIII:2013}, and $P_c$ states~\cite{LHCb:2015yax,LHCb:2019kea}, among others, have gradually established that multiquark systems are not merely theoretical predictions but, in several cases, genuine physical states.
The study of multiquark states provides a powerful window into nonperturbative QCD dynamics, the hadron spectrum, and the internal structure of hadrons.

In 2020, the LHCb Collaboration reported two resonance-like structures, \(X_0(2900)\) and \(X_1(2900)\), in the \(D^-K^+\) invariant-mass spectrum of the decay \(B^+\to D^+D^-K^+\)~\cite{LHCb:2020bls,LHCb:2020pxc}. With minimal quark content \(\bar{c}\bar{s}ud\), they stand as candidates for fully open-flavor tetraquark states comprising four distinct quark flavors. This observation has sparked considerable interest in singly heavy tetraquarks and, more broadly, in related singly heavy pentaquark systems of the type \(qqqq\bar{Q}\).

Indeed, extensive research efforts have been devoted to \(qqqq\bar{Q}\) pentaquark systems. However, different studies have yielded inconsistent results, and the nature of this system still calls for further investigation. On the experimental side, the H1 Collaboration reported a \(D^*p\) peak at \(3099\pm3\pm5\) MeV with a width of \(12\pm3\) MeV~\cite{H1:2004gdk}, but this resonance was not confirmed by other independent experiments~\cite{E791:1997xzq,E791:1999pcs,ZEUS:2004lsr,FOCUS:2005cja,BaBar:2006fkg,BaBar:2006wnt}. 
On the theoretical side, predictions for the energies of compact \(qqqq\bar{Q}\) states vary widely among different studies. For example, Genovese \textit{et al.}, using the chiral constituent quark model, found no bound compact \(qqqq\bar{Q}\) states; even the lowest-lying state lies nearly 400 MeV above the corresponding baryon-meson threshold~\cite{Genovese:1997tm}. Conversely, within the color-magnetic interaction (CMI) model, An \textit{et al.} predicted that the compact \(qqqq\bar{Q}\) states lie very close to the threshold, at less than 20 MeV above the baryon-meson threshold~\cite{An:2020vku}. 
Whether stable compact $qqqq\bar{Q}$ pentaquark states exist remains an open question and motivates further dedicated studies. 

To systematically investigate the properties of $qqqq\bar{Q}$ pentaquark systems within the constituent quark model, an accurate solution to the many-body Schrödinger equation is essential. 
Currently, the most prevalent numerical methods in the quark model are the Gaussian expansion method (GEM)~\cite{Hiyama:2003cu} and diffusion Monte Carlo (DMC) method~\cite{Troyer:2004ge,Gordillo:2024blx}. 
However, GEM inherently suffers from the curse of dimensionality, where the required basis size scales exponentially with the number of constituent quarks; meanwhile, the DMC approach is severely constrained by the ubiquitous fermion sign problem. 
To overcome these technical bottlenecks, deep-neural-network-based variational Monte Carlo (DNN-based VMC) approaches have emerged as a highly promising paradigm~\cite{Carleo:2016svm,HAN2019108929,PhysRevResearch.2.033429}. 
Very recently, Wu \textit{et al.} introduced the DeepQuark architecture into the quark model~\cite{Wu:2025wvv}, using deep neural networks as variational ans\"atze to solve the many-body Schr\"odinger equation. 
This formulation achieved high accuracy, low computational cost, and efficient treatment of complex many-body potentials. 
Building upon this progress, Li \textit{et al.} extended the DNN-based VMC framework to fully heavy tetraquark and pentaquark systems~\cite{Li:2026hol} and found that it always yields lower ground-state energies than conventional GEM calculations. 
These results suggest that DNN-based VMC approaches hold considerable promise for applications in the quark model.

In this work, we adopt the DNN-based VMC approach to study the compact \(qqqq\bar{Q}\) systems by computing their ground-state energies, aiming to investigate whether compact bound states exist. 
This paper is organized as follows. In Sec.~\ref{sec:2}, we briefly introduce the Hamiltonian and the DNN-based VMC approach used in this work. The resulting mass spectra and a discussion of our numerical results are presented in Sec.~\ref{sec:3}. Finally, a brief summary is given in the final section.

\section{HAMILTONIAN AND DNN-based VMC approach}\label{sec:2}
\subsection{Hamiltonian}
The nonrelativistic five-body Hamiltonian for the $qqqq\bar{Q}$ pentaquark system is given by

\begin{equation}\label{eq:hamitonian}
H = \sum_{i=1}^{5} \left( m_i + \frac{\mathbf{p}_i^2}{2m_i} \right) - T_{\mathrm{CM}} + \sum_{i<j}^{5} V_{ij}(\mathbf{r}_{ij}),
\end{equation}
where $m_i$ and $\mathbf{p}_i$ denote the mass and momentum of the $i$-th (anti)quark, respectively. 
$T_{\mathrm{CM}}$ is the kinetic energy of the center-of-mass motion, and $\mathbf{r}_{ij} = \mathbf{r}_i - \mathbf{r}_j$ represents the relative coordinate between particles $i$ and $j$. The term $V_{ij}$ accounts for the pairwise two-body interaction.

Since low-energy QCD is nonperturbative, the explicit form of \(V_{ij}\) is unknown. We therefore adopt the widely used AL1 potential~\cite{Semay:1994ht,Silvestre-Brac:1996myf} as an effective substitute for \(V_{ij}\). It consists of a phenomenological color-confinement term, a one-gluon-exchange (OGE) Coulomb term, and an OGE color-magnetic term:
\begin{equation}\label{eq:AL1}
\begin{split}
V_{ij}(\mathbf{r}_{ij}) = {}& -\frac{3}{16} \boldsymbol{\lambda}_i^c \cdot \boldsymbol{\lambda}_j^c \Bigg( -\frac{\kappa}{r_{ij}} + \lambda r_{ij} - \Lambda \\
& + \frac{8\pi \kappa'}{3 m_i m_j} \frac{\exp(-r_{ij}^2 / r_0^2)}{\pi^{3/2} r_0^3} \mathbf{s}_i \cdot \mathbf{s}_j \Bigg),
\end{split}
\end{equation}
with the regularized smearing parameter $r_0$ defined as
\begin{equation}
r_0 = A \left( \frac{2 m_i m_j}{m_i + m_j} \right)^{-B}.
\end{equation}
Here, $\boldsymbol{\lambda}^c$ denotes the $\mathrm{SU}(3)$ color Gell-Mann matrices (with $\boldsymbol{\lambda}^c$ replaced by $-\boldsymbol{\lambda}^{c*}$ for an antiquark), and $\mathbf{s}_i$ is the spin operator of the $i$-th (anti)quark. 
The potential parameters, determined by fitting the conventional meson and baryon spectra (see Refs.~\cite{Semay:1994ht,Silvestre-Brac:1996myf} for details), are listed in Table~\ref{tab:para_AL1}. They are adopted in the present calculation without further adjustment.

\begin{table}[htbp]
\centering
\caption{Parameters in the AL1 quark model.}
\label{tab:para_AL1}
\begin{tabular*}{\columnwidth}{@{\extracolsep{\fill}}lc}
\toprule
Parameter & Value \\
\midrule
$m_u(m_d)$ & $0.315\,\mathrm{GeV}$ \\
$m_c$ & $1.836\,\mathrm{GeV}$ \\
$m_b$ & $5.227\,\mathrm{GeV}$ \\
$\kappa$ & $0.5069$ \\
$\kappa'$ & $1.8609$ \\
$\lambda$ & $0.1653\,\mathrm{GeV}^2$ \\
$\Lambda$ & $0.8321\,\mathrm{GeV}$ \\
$B$ & $0.2204$ \\
$A$ & $1.6553\,\mathrm{GeV}^{B-1}$ \\
\bottomrule
\end{tabular*}
\end{table}

\subsection{DNN-based VMC approach}
Exact solutions to the quantum many-body problem require solving the multi-particle Schrödinger equation; however, the dimension of the Hilbert space scales exponentially with particle number, causing exact methods to rapidly encounter an exponential wall. To circumvent this limitation, variational Monte Carlo (VMC) introduces a parameterized trial wave function $\psi_{\mathbf{\theta}}$ grounded in the variational principle,
\begin{equation}
E_{\mathbf{\theta}} = \frac{\langle \psi_{\mathbf{\theta}}|H|\psi_{\mathbf{\theta}}\rangle}{\langle \psi_{\mathbf{\theta}}|\psi_{\mathbf{\theta}}\rangle} \ge E_0,
\end{equation}
estimating the energy expectation value $E_{\mathbf{\theta}}$ via stochastic sampling and optimizing the parameters $\mathbf{\theta}$ toward the ground-state energy $E_0$. Nevertheless, traditional ansatzes such as the Slater-Jastrow form exhibit limited expressiveness for strongly correlated many-body effects, inherently constraining the attainable accuracy of VMC. 

Inspired by the deep learning paradigm, neural-network variational Monte Carlo incorporates deep neural networks as wave-function ansatzes within the VMC framework, significantly enhancing the capability to capture intricate quantum correlations. 
Specifically, DNN-based VMC parameterizes the many-body wave function as a neural network $\psi_{\mathbf{\theta}}(\mathbf{R})$, samples spatial configurations $\mathbf{R}$ from the probability distribution $|\psi_{\mathbf{\theta}}(\mathbf{R})|^2$ via Markov chain Monte Carlo, and evaluates $E_{\mathbf{\theta}}$ using the sample average of the local energy,
\begin{equation}
E_{\mathrm{loc}}(\mathbf{R}) = \frac{H\psi_{\mathbf{\theta}}(\mathbf{R})}{\psi_{\mathbf{\theta}}(\mathbf{R})}.
\end{equation}
The variational parameters $\mathbf{\theta}$ are then optimized via automatic differentiation coupled with gradient-descent techniques to minimize $E_{\mathbf{\theta}}$. This paradigm preserves the strict variational bound and favorable Monte Carlo scalability of conventional VMC while providing unprecedented representation capacity for complex many-body entanglement. 
The DNN-based VMC approach has been successfully applied to atomic and molecular physics~\cite{HAN2019108929,
PhysRevResearch.2.033429,Hermann:2020xqs}, condensed matter~\cite{Li:2022cbn,Kim:2023fwy}, and nuclear physics~\cite{Keeble:2019bkv,Adams:2020aax,Yang:2022esu,Yang:2022rlw,Yang:2024wsg,Fore:2024exa,Yang:2025mhg}, among other fields, achieving high accuracy and showing promise for applications in other fields.

Recently, Wu \textit{et al.} incorporated the DNN-based VMC approach into the quark model and developed the DeepQuark architecture~\cite{Wu:2025wvv}. In comparison with the conventional Gaussian expansion method, this approach was reported to yield systematically lower ground-state energies for pentaquark systems, suggesting that it may provide a more accurate description of pentaquark ground states~\cite{Li:2026hol}. To avoid the curse of dimensionality inherent in the Gaussian expansion method and to ensure the reliability of the final results, we adopt this approach to calculate the \(qqqq\bar{Q}\) systems.

The Hamiltonian employed in this work is given in
Eq.~(\ref{eq:hamitonian}). The total wave function of the
pentaquark system consists of color, spin, flavor, and spatial
components. The color, spin, and flavor components are
constructed to satisfy the required permutation symmetries.
Their explicit forms are presented in Appendix~\ref{app:wf},
with further details available in
Refs.~\cite{An:2020jix,xuCompleteBasisPentaquark2019,
xuEstimationGroundState2014,yanConstructionMultiquarkStates2012}.
For a given configuration $\Psi_a$, the total wave function
is expressed as
\begin{equation}
    \Psi_a(\mathbf{x})
    = \psi_a(\mathbf{x};\theta_a)\Phi_a,
\end{equation}
where $\Phi_a$ denotes the color-spin-flavor
wave function and $\psi_a$ is the corresponding spatial
wave function.

The spatial wave function is parameterized as
\begin{equation}
    \psi_a(\mathbf{x};\theta_a)
    = f_{\mathrm{NN}}(\mathbf{x};\theta_a)
    \prod_{i<j}\exp\left(-\frac{r_{ij}^{2}}{b^{2}}\right),
\end{equation}
where $\mathbf{x}=(\mathbf{r}_{i},|\mathbf{r}_{i}-\mathbf{r}_{j}|)$ includes the
(anti)quark coordinates in the center-of-mass frame and
all pairwise distances, and $\theta_a$ denotes the
variational parameters of the neural network.
To ensure full permutation symmetry among the four light
quarks, the neural-network factor is constructed as
\begin{equation}
    f_{\mathrm{NN}}(\mathbf{x};\theta_a)
    = \exp\left[
    \frac{1}{4!}\sum_{P\in S_4}
    g_{\mathrm{NN}}(P\mathbf{x};\theta_a)
    \right],
\end{equation}
where $S_4$ is the permutation group of the four light
quarks, and $g_{\mathrm{NN}}$ denotes the output of a deep
neural network with four fully connected hidden layers
and $\tanh$ activation functions.
The Gaussian factor provides a spatially localized boundary
condition, with $b=2\text{--}4~\mathrm{fm}$ chosen following
Ref.~\cite{Wu:2025wvv}.

For each configuration, the spatial wave function is independently optimized using the DNN-based VMC method, yielding the corresponding variational energy. For states with multiple configurations sharing the same $I(J^P)$ quantum numbers, the off-diagonal Hamiltonian matrix elements are evaluated by Monte Carlo sampling using the optimized spatial wave functions and the corresponding color-spin-flavor transition coefficients. The resulting Hamiltonian matrix is then diagonalized to obtain the variational energy eigenvalues and configuration-mixing coefficients. This treatment follows the Rayleigh--Ritz variational principle, with the independently optimized wave functions spanning a finite-dimensional variational subspace. Unlike the original DeepQuark approach~\cite{Wu:2025wvv}, which incorporates different configurations into a common neural-network ansatz for simultaneous optimization, our method accounts for configuration mixing through Hamiltonian matrix diagonalization after independent variational optimizations.

\section{RESULTS AND DISCUSSION}\label{sec:3}

\begin{table*}[htbp]
\centering
\small
\renewcommand{\arraystretch}{1.4}
\setlength{\tabcolsep}{4pt}
\caption{Predicted mass spectra and eigenvectors for the $qqqq\bar{c}$ ($q=u,d$) pentaquark states with quantum numbers $I(J^P)$. 
The configuration is denoted by
$\bigl\{[qqqq]_{c_4}^{s_4}\,[\bar{c}]_{c_1}^{s_1}\bigr\}_{c_5}^{s_5}$,
where $c_4$ ($s_4$) is the color (spin) representation of the
four light quark cluster, $c_1$ ($s_1$) that of the heavy antiquark, and
$c_5$ ($s_5$) the total color and spin of the state. 
Also listed are the allowed $S$-wave baryon-meson channels, the lowest baryon-meson threshold $M_{\text{thr}}$, and the mass gap $\Delta M_{\min} = M_{qqqq\bar{c}} - M_{\text{thr}}$. 
The $M_{\text{thr}}$ are obtained by summing the corresponding baryon and meson masses calculated using DNN-based VMC with the AL1 model. 
All masses are in MeV.}
\label{tab:mass_qqqqc}
\begin{tabular*}{\textwidth}{@{\extracolsep{\fill}}c c c c c c c c@{}}
\toprule
$I(J^{P})$ & Configuration & $\langle H \rangle$ & Eigenvector & Mass & Channel & Lowest $M_{\text{thr}}$ & $\Delta M_{\min}$ \\
\midrule
$2\bigl(\tfrac{3}{2}^-\bigr)$ & $\{[qqqq]_3^{1}[\bar{c}]_{\bar{3}}^{1/2}\}_1^{3/2}$ & 3670 & 1 & 3670 & $\Delta \bar{D},\ \Delta \bar{D}^{*}$ & $\Delta \bar{D}\,(3169)$ & $+501$ \\
\addlinespace
$2\bigl(\tfrac{1}{2}^-\bigr)$ & $\{[qqqq]_3^{1}[\bar{c}]_{\bar{3}}^{1/2}\}_1^{1/2}$ & 3723 & 1 & 3723 & $\Delta \bar{D}^{*}$ & $\Delta \bar{D}^{*}\,(3323)$ & $+400$ \\
\addlinespace
$1\bigl(\tfrac{5}{2}^-\bigr)$ & $\{[qqqq]_3^{2}[\bar{c}]_{\bar{3}}^{1/2}\}_1^{5/2}$ & 3584 & 1 & 3584 & $\Delta \bar{D}^{*}$ & $\Delta \bar{D}^{*}\,(3323)$ & $+261$ \\
\addlinespace
\multirow{2}{*}{$1\bigl(\tfrac{3}{2}^-\bigr)$}
& $\{[qqqq]_3^{2}[\bar{c}]_{\bar{3}}^{1/2}\}_1^{3/2}$
& \multirow{2}{*}{$\begin{pmatrix} 3535 & -48 \\ -48 & 3490 \end{pmatrix}$}
& \multirow{2}{*}{$\begin{bmatrix} -0.843 & 0.536 \\ -0.536 & -0.843 \end{bmatrix}$}
& \multirow{2}{*}{$\begin{bmatrix} 3565 \\ 3459 \end{bmatrix}$}
& \multirow{2}{*}{$N\bar{D}^{*},\ \Delta \bar{D},\ \Delta \bar{D}^{*}$}
& \multirow{2}{*}{$N\bar{D}^{*}\,(3011)$}
& \multirow{2}{*}{$\begin{matrix} +554 \\ +448 \end{matrix}$} \\
& $\{[qqqq]_3^{1}[\bar{c}]_{\bar{3}}^{1/2}\}_1^{3/2}$ & & & & & & \\
\addlinespace
\multirow{2}{*}{$1\bigl(\tfrac{1}{2}^-\bigr)$}
& $\{[qqqq]_3^{1}[\bar{c}]_{\bar{3}}^{1/2}\}_1^{1/2}$
& \multirow{2}{*}{$\begin{pmatrix} 3505 & -31 \\ -31 & 3460 \end{pmatrix}$}
& \multirow{2}{*}{$\begin{bmatrix} -0.890 & 0.454 \\ -0.454 & -0.890 \end{bmatrix}$}
& \multirow{2}{*}{$\begin{bmatrix} 3520 \\ 3444 \end{bmatrix}$}
& \multirow{2}{*}{$N\bar{D},\ N\bar{D}^{*},\ \Delta \bar{D}^{*}$}
& \multirow{2}{*}{$N\bar{D}\,(2858)$}
& \multirow{2}{*}{$\begin{matrix} +662 \\ +586 \end{matrix}$} \\
& $\{[qqqq]_3^{0}[\bar{c}]_{\bar{3}}^{1/2}\}_1^{1/2}$ & & & & & & \\
\addlinespace
$0\bigl(\tfrac{3}{2}^-\bigr)$ & $\{[qqqq]_3^{1}[\bar{c}]_{\bar{3}}^{1/2}\}_1^{3/2}$ & 3410 & 1 & 3410 & $N\bar{D}^{*}$ & $N\bar{D}^{*}\,(3011)$ & $+399$ \\
\addlinespace
$0\bigl(\tfrac{1}{2}^-\bigr)$ & $\{[qqqq]_3^{1}[\bar{c}]_{\bar{3}}^{1/2}\}_1^{1/2}$ & 3324 & 1 & 3324 & $N\bar{D},\ N\bar{D}^{*}$ & $N\bar{D}\,(2858)$ & $+466$ \\
\bottomrule
\end{tabular*}
\end{table*}

\begin{table*}[htbp]
\centering
\small
\renewcommand{\arraystretch}{1.4}
\setlength{\tabcolsep}{4pt}
\caption{Predicted mass spectra and eigenvectors for the $qqqq\bar{b}$ ($q=u,d$) pentaquark states with quantum numbers $I(J^P)$. 
The configuration is denoted by
$\bigl\{[qqqq]_{c_4}^{s_4}\,[\bar{b}]_{c_1}^{s_1}\bigr\}_{c_5}^{s_5}$,
where $c_4$ ($s_4$) is the color (spin) representation of the
four light quark cluster, $c_1$ ($s_1$) that of the heavy antiquark, and
$c_5$ ($s_5$) the total color and spin of the state. 
Also listed are the allowed $S$-wave baryon-meson channels, the lowest baryon-meson threshold $M_{\text{thr}}$, and the mass gap $\Delta M_{\min} = M_{qqqq\bar{b}} - M_{\text{thr}}$. The $M_{\text{thr}}$ are obtained by summing the corresponding baryon and meson masses calculated using DNN-based VMC with the AL1 model. All masses are in MeV.}
\label{tab:mass_qqqqb}
\begin{tabular*}{\textwidth}{@{\extracolsep{\fill}}c c c c c c c c@{}}
\toprule
$I(J^{P})$ & Configuration & $\langle H \rangle$ & Eigenvector & Mass & Channel & Lowest $M_{\text{thr}}$ & $\Delta M_{\min}$ \\
\midrule
$2\bigl(\tfrac{3}{2}^-\bigr)$ & $\{[qqqq]_3^{1}[\bar{b}]_{\bar{3}}^{1/2}\}_1^{3/2}$ & 7026 & 1 & 7026 & $\Delta B,\ \Delta B^{*}$ & $\Delta B\,(6600)$ & $+426$ \\
\addlinespace
$2\bigl(\tfrac{1}{2}^-\bigr)$ & $\{[qqqq]_3^{1}[\bar{b}]_{\bar{3}}^{1/2}\}_1^{1/2}$ & 7048 & 1 & 7048 & $\Delta B^{*}$ & $\Delta B^{*}\,(6657)$ & $+391$ \\
\addlinespace
$1\bigl(\tfrac{5}{2}^-\bigr)$ & $\{[qqqq]_3^{2}[\bar{b}]_{\bar{3}}^{1/2}\}_1^{5/2}$ & 6921 & 1 & 6921 & $\Delta B^{*}$ & $\Delta B^{*}\,(6657)$ & $+264$ \\
\addlinespace
\multirow{2}{*}{$1\bigl(\tfrac{3}{2}^-\bigr)$}
& $\{[qqqq]_3^{2}[\bar{b}]_{\bar{3}}^{1/2}\}_1^{3/2}$
& \multirow{2}{*}{$\begin{pmatrix} 6899 & -19 \\ -19 & 6840 \end{pmatrix}$}
& \multirow{2}{*}{$\begin{bmatrix} -0.959 & 0.282 \\ -0.282 & -0.959 \end{bmatrix}$}
& \multirow{2}{*}{$\begin{bmatrix} 6904 \\ 6834 \end{bmatrix}$}
& \multirow{2}{*}{$NB^{*},\ \Delta B,\ \Delta B^{*}$}
& \multirow{2}{*}{$NB^{*}\,(6346)$}
& \multirow{2}{*}{$\begin{matrix} +558 \\ +488 \end{matrix}$} \\
& $\{[qqqq]_3^{1}[\bar{b}]_{\bar{3}}^{1/2}\}_1^{3/2}$ & & & & & & \\
\addlinespace
\multirow{2}{*}{$1\bigl(\tfrac{1}{2}^-\bigr)$}
& $\{[qqqq]_3^{1}[\bar{b}]_{\bar{3}}^{1/2}\}_1^{1/2}$
& \multirow{2}{*}{$\begin{pmatrix} 6846 & -12 \\ -12 & 6804 \end{pmatrix}$}
& \multirow{2}{*}{$\begin{bmatrix} -0.966 & 0.256 \\ -0.256 & -0.966 \end{bmatrix}$}
& \multirow{2}{*}{$\begin{bmatrix} 6849 \\ 6800 \end{bmatrix}$}
& \multirow{2}{*}{$NB,\ NB^{*},\ \Delta B^{*}$}
& \multirow{2}{*}{$NB\,(6289)$}
& \multirow{2}{*}{$\begin{matrix} +560 \\ +511 \end{matrix}$} \\
& $\{[qqqq]_3^{0}[\bar{b}]_{\bar{3}}^{1/2}\}_1^{1/2}$ & & & & & & \\
\addlinespace
$0\bigl(\tfrac{3}{2}^-\bigr)$ & $\{[qqqq]_3^{1}[\bar{b}]_{\bar{3}}^{1/2}\}_1^{3/2}$ & 6735 & 1 & 6735 & $NB^{*}$ & $NB^{*}\,(6346)$ & $+389$ \\
\addlinespace
$0\bigl(\tfrac{1}{2}^-\bigr)$ & $\{[qqqq]_3^{1}[\bar{b}]_{\bar{3}}^{1/2}\}_1^{1/2}$ & 6700 & 1 & 6700 & $NB,\ NB^{*}$ & $NB\,(6289)$ & $+411$ \\
\bottomrule
\end{tabular*}
\end{table*}

In this section, we employ the DNN-based VMC approach~\cite{Wu:2025wvv} to study the mass spectra of compact $qqqq\bar{Q}$ ($q=u,d$; $Q=c,b$) pentaquark systems within the AL1 constituent quark potential model~\cite{Semay:1994ht,Silvestre-Brac:1996myf}.
Widely adopted in multiquark spectroscopy, the AL1 potential consists of a phenomenological color-confinement interaction, an OGE color-Coulomb term, and an OGE color-magnetic interaction, as given in Eq.~(\ref{eq:AL1}). 
The ability of deep neural networks to represent high-dimensional wave functions makes the DNN-based VMC approach a flexible and efficient tool for multiquark calculations, while helping to reduce the computational challenges associated with conventional basis expansion methods. 

\begin{figure}[htbp]
    \centering
    % Replace with your image file name
    \includegraphics[width=\linewidth]{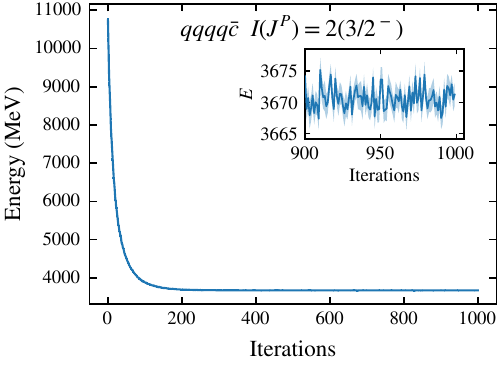}
    \caption{Convergence of the energy optimization for the \(qqqq\bar{c}\) with \(I(J^P)=2(3/2^-)\) state by the DNN-based VMC approach. The horizontal and vertical axes correspond to the optimization iterations and the system energy, respectively. The shaded band represents the Monte Carlo statistical standard error (relative error $<0.1\%$). }
    \label{fig:iteration}
\end{figure}

Figure~\ref{fig:iteration} illustrates the energy optimization and convergence for the pentaquark system using the DNN-based VMC approach, with the \(qqqq\bar{c}\) system and quantum numbers \(I(J^P)=2(3/2^-)\) as an example.
The horizontal axis represents the number of optimization iterations, while the vertical axis denotes the energy of the system in MeV. 
The shaded region indicates the Monte Carlo statistical standard error, with a relative error of less than $0.1\%$.

As shown in Fig.~\ref{fig:iteration}, the initial energy is relatively high due to the random initialization of the neural network parameters. 
However, driven by the gradient descent algorithm, the energy decays rapidly and reaches a convergence plateau within approximately $400$ iterations. The inset highlights the microscopic energy fluctuations from iteration $900$ to $1000$, confirming that the parameter optimization has settled into a highly stable ground state region. The final energy of every pentaquark state is obtained by taking the statistical average over the last $100$ iterations.

\begin{figure*}[htbp] 
    \centering
    \includegraphics[width=0.48\textwidth]{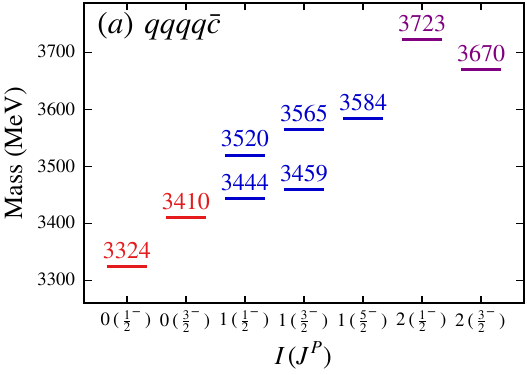}
    \hfill 
    \includegraphics[width=0.48\textwidth]{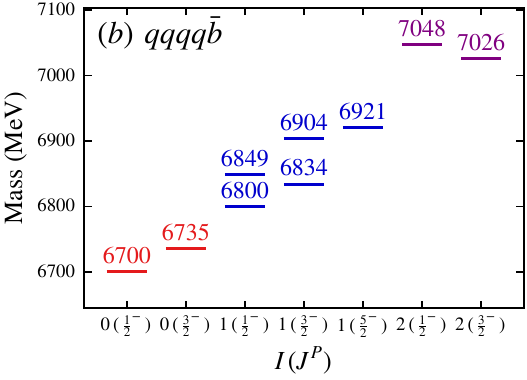}
    
    \caption{Predicted mass spectra of the (a) $qqqq\bar{c}$ and (b) $qqqq\bar{b}$ systems, where states with different isospin values are distinguished by different colors.}
    \label{fig:mass}
\end{figure*}

The predicted mass spectra for the \(qqqq\bar{c}\) and \(qqqq\bar{b}\) (\(q=u,d\)) systems are summarized in Tables~\ref{tab:mass_qqqqc} and~\ref{tab:mass_qqqqb} and displayed in Fig.~\ref{fig:mass}. For each state, we list the allowed \(S\)-wave baryon-meson channels, the lowest baryon-meson threshold \(M_{\text{thr}}\), and the mass gap \(\Delta M_{\min}=M_{qqqq\bar{Q}}-M_{\text{thr}}\). All predicted states lie above their lowest allowed thresholds. For the \(qqqq\bar{c}\) system, \(\Delta M_{\min}\) ranges from \(+261\) to \(+662\) MeV; for the \(qqqq\bar{b}\) system, the corresponding range is \(+264\) to \(+560\) MeV. Hence, these states cannot form genuine bound states and could decay via \(S\)-wave rearrangement into the corresponding baryon-meson channels easily. 
However, we should emphasize that this conclusion applies only to compact \(qqqq\bar{Q}\) configurations. Whether the full five-body systems support bound states below threshold remains an open question. 
The compact \(qqqq\bar{Q}\) systems closest to threshold are the \(1(5/2^-)\) states, with \(\Delta M_{\min}=+261\) MeV for \(qqqq\bar{c}\) and \(+264\) MeV for \(qqqq\bar{b}\), suggesting that they are the most promising compact candidates for experimental observation.

Using the DNN-based VMC method with the AL1 interaction, Song \textit{et al.} found that the variational energies of the \(qqqq\bar c\) and \(qqqq\bar b\) systems in the \(I(J^P)=0(1/2^-)\) channel approach the \(N\bar D\) and \(NB\) thresholds from above, respectively~\cite{Song:2026snj}. A possible reason for the higher energies obtained here is that Song \textit{et al.} considered both compact and molecular structures of the \(qqqq\bar{Q}\) systems, whereas our calculations are restricted to compact pentaquark configurations.

Figure~\ref{fig:mass} reveals a pronounced isospin dependence in the mass spectra, with the mass increasing monotonically with isospin \(I\) at fixed \(J^P\). In the \(qqqq\bar{c}\) system, the \(I=2\) states lie at \(3670\) and \(3723\) MeV, the \(I=0\) states at \(3410\) and \(3324\) MeV, and the \(I=1\) states between them at \(3444\)--\(3584\) MeV. The \(qqqq\bar{b}\) system exhibits the same pattern. This trend arises mainly from the color-magnetic interaction. As \(I\) gradually increases, the light-quark flavor-spin configuration becomes more symmetric, and the color-magnetic interaction gradually shifts from attractive to repulsive, thereby increasing the total mass. This trend has also been found in Refs.~\cite{An:2020vku,Sharma:2024ayl}. 
This mass ordering provides a useful criterion for inferring the isospin of pentaquark states in experiments. The same trend in the charmed and bottom systems also indicates that this behavior is governed mainly by the light-quark degrees of freedom.

Tables~\ref{tab:mass_qqqqc} and~\ref{tab:mass_qqqqb} further reveal that configuration mixing is non-negligible for the \(I=1\) states with the same \(J^P\). A quantitative comparison reveals that the mixing is significantly stronger in the \(qqqq\bar{c}\) system than in the \(qqqq\bar{b}\) system. For the \(1(3/2^-)\) state, the off-diagonal matrix element in the \(qqqq\bar{c}\) system is \(-48\) MeV, with eigenvector \((-0.843,\,0.536)\) and a mixing angle of about \(32^\circ\). In contrast, for \(qqqq\bar{b}\), it is only \(-19\) MeV, with eigenvector \((-0.959,\,0.282)\) and a mixing angle of about \(16^\circ\). For the \(1(1/2^-)\) state, the corresponding mixing angles are \(27^\circ\) and \(15^\circ\), respectively. 
These mixings arise from the color-magnetic interaction term \((\boldsymbol{\lambda}_i^c \cdot \boldsymbol{\lambda}_j^c\, \mathbf{s}_i \cdot \mathbf{s}_j)\), whose strength scales as \(1/(m_i m_j)\). Since \(m_b > m_c\), this term induces weaker mixing in the \(qqqq\bar{b}\) system, so that its states are closer to pure configurations. Mixing modifies the internal composition of the physical states and thus affects their decay branching ratios; this difference should be experimentally distinguishable through different decay modes.

\begin{table}[htbp]
  \centering
  \small
  \setlength{\tabcolsep}{4pt}
  \renewcommand{\arraystretch}{1.05}
  \caption{Root-mean-square radii of the
    \(qqqq\bar{c}\) and \(qqqq\bar{b}\) systems. The masses and
    root-mean-square radii are in units of MeV and fm, respectively.}
  \label{tab:rms}
  \begin{tabular*}{\columnwidth}{@{\extracolsep{\fill}}
    c
    c
    S[table-format=4.0]
    S[table-format=1.3]
    S[table-format=1.3]
    S[table-format=1.3]@{}}
    \toprule
    System
      & \(I(J^{P})\)
      & {Mass}
      & {\(\sqrt{\langle r^{2}_{qq}\rangle}\)}
      & {\(\sqrt{\langle r^{2}_{q\bar{Q}}\rangle}\)}
      & {\(\sqrt{\langle r^{2}_{\mathrm{CM}}\rangle}\)} \\
    \midrule

    \multirow{9}{*}{\(qqqq\bar{c}\)}
      & \(2(3/2^{-})\) & 3670 & 1.078 & 0.873 & 0.667 \\
      & \(2(1/2^{-})\) & 3723 & 1.107 & 0.904 & 0.685 \\
      & \(1(5/2^{-})\) & 3584 & 1.030 & 0.855 & 0.649 \\
      & \(1(3/2^{-})\) & 3565 & 1.014 & 0.832 & 0.635 \\
      & \(1(3/2^{-})\) & 3459 & 0.993 & 0.827 & 0.629 \\
      & \(1(1/2^{-})\) & 3520 & 0.990 & 0.832 & 0.627 \\
      & \(1(1/2^{-})\) & 3444 & 0.975 & 0.815 & 0.617 \\
      & \(0(3/2^{-})\) & 3410 & 0.947 & 0.792 & 0.601 \\
      & \(0(1/2^{-})\) & 3324 & 0.918 & 0.770 & 0.583 \\

    \addlinespace

    \multirow{9}{*}{\(qqqq\bar{b}\)}
      & \(2(3/2^{-})\) & 7026 & 1.103 & 0.830 & 0.693 \\
      & \(2(1/2^{-})\) & 7048 & 1.106 & 0.825 & 0.695 \\
      & \(1(5/2^{-})\) & 6921 & 1.047 & 0.794 & 0.662 \\
      & \(1(3/2^{-})\) & 6904 & 1.024 & 0.786 & 0.657 \\
      & \(1(3/2^{-})\) & 6834 & 1.005 & 0.780 & 0.648 \\
      & \(1(1/2^{-})\) & 6849 & 1.017 & 0.781 & 0.649 \\
      & \(1(1/2^{-})\) & 6800 & 0.989 & 0.766 & 0.639 \\
      & \(0(3/2^{-})\) & 6735 & 0.951 & 0.753 & 0.628 \\
      & \(0(1/2^{-})\) & 6700 & 0.951 & 0.739 & 0.619 \\

    \bottomrule
  \end{tabular*}
\end{table}

The root-mean-square radii of the \(qqqq\bar{Q}\) systems are also calculated and listed in the last three columns of Table~\ref{tab:rms}. The resulting radii are small: \(\sqrt{\langle r_{qq}^{2}\rangle}=0.92\text{--}1.11~\mathrm{fm}\), \(\sqrt{\langle r_{q\bar{Q}}^{2}\rangle}=0.74\text{--}0.90~\mathrm{fm}\), and \(\sqrt{\langle r_{\mathrm{CM}}^{2}\rangle}=0.58\text{--}0.70~\mathrm{fm}\). These small values indicate that the \(qqqq\bar{Q}\) systems are very compact, consistent with the assumption of compact \(qqqq\bar{Q}\) pentaquark states. In all cases, \(\sqrt{\langle r_{q\bar{Q}}^{2}\rangle}\) is smaller than \(\sqrt{\langle r_{qq}^{2}\rangle}\), indicating that the heavy antiquark is embedded in the light-quark cloud rather than spatially separated from it. Moreover, the \(qqqq\bar{b}\) states exhibit slightly smaller \(\sqrt{\langle r_{q\bar{Q}}^{2}\rangle}\) than their \(qqqq\bar{c}\) counterparts, consistent with the heavier \(b\) antiquark being more strongly localized.

In addition, as shown in Table~\ref{tab:rms}, the root-mean-square radii of the pentaquark systems increase systematically with isospin \(I\), implying that states with higher isospin possess a more spatially extended light-quark cloud. This behavior can still be attributed mainly to the color-magnetic interaction: in low-\(I\) states, the color-magnetic attraction is stronger and renders the system more compact, whereas in high-\(I\) states it is weakened or even becomes repulsive, leading to larger radii.

\section{summary}\label{sec:4}

In this work, we have studied the compact singly heavy pentaquark systems
$qqqq\bar{Q}$ ($q=u,d$; $Q=c,b$) within the AL1 constituent quark model, solving the
five-body Schr\"odinger equation with the DNN-based VMC approach. The wave function is
constructed by combining a symmetry-constrained color-spin-flavor wave function with
a spatial wave function parameterized by a deep neural network. 
It should be emphasized that only compact pentaquark configurations are considered in this work. 
Leveraging the remarkable expressiveness of deep neural network, this approach attains exceptional computational accuracy while circumventing the curse of dimensionality inherent in conventional GEM, thereby ensuring the reliability of the final results. 

All predicted compact \(qqqq\bar{Q}\) pentaquark states lie above their lowest allowed \(S\)-wave baryon-meson thresholds. The minimal mass gaps range from \(+261\) to \(+662~\mathrm{MeV}\) for the \(qqqq\bar{c}\) system and from \(+264\) to \(+560~\mathrm{MeV}\) for the \(qqqq\bar{b}\) system. Consequently, our results suggest compact \(qqqq\bar{Q}\) systems cannot form stable bound states. Nevertheless, it should be noted that whether the full five-body systems support bound states below threshold remains an open question.

The mass spectrum exhibits a pronounced isospin dependence, with the mass increasing
monotonically with $I$ for a given $J^P$, thereby offering a useful criterion for
identifying the isospin of experimental candidates. Configuration mixing among $I=1$
states with identical $J^P$ is non-negligible and is distinctly stronger in the charmed
sector than in the bottom sector. This contrast arises from the color-magnetic
interaction, whose strength scales as $1/(m_i m_j)$; since $m_b > m_c$, the mixing is
suppressed in the heavier bottom system.

Finally, the calculated root-mean-square radii are consistent with the assumption of compact \(qqqq\bar{Q}\) pentaquark states. Moreover, \(\sqrt{\langle r_{qq}^{2}\rangle}>\sqrt{\langle r_{q\bar{Q}}^{2}\rangle}\), indicating that the heavy antiquark is embedded in the light-quark cloud rather than spatially separated from it.

\begin{acknowledgments}
This work was supported by the Major Scientific and Technological Innovation Team Development Program of Nanchang Normal University (Artificial Intelligence-Enabled Materials Computation and Smart Learning Innovation Center, Grant No.~NCNUCXTD002), the Early-Career Young Talent Cultivation Program (Grant No.~20262BEJ730082), and the Doctoral Research Start-up Fund of Nanchang Normal University (Grant Nos.~NSBSJJ2025060, NSBSJJ2025006, NSBSJJ2026009, and NSBSJJ2026011).
\end{acknowledgments}

\appendix

\section{WAVE FUNCTIONS OF $qqqq\bar{Q}$ SYSTEMS}
\label{app:wf}

In this Appendix we construct the color, spin, and isospin wave
functions of the $qqqq\bar{Q}$ ($q=u,d$; $Q=c,b$) systems. 
The four light quarks are labeled $1,2,3,4$ and the heavy
antiquark is labeled $5$. We consider $S$-wave configurations whose
spatial wave functions $\psi_a$ are fully symmetric under permutations of the
four light quarks. The total wave function must satisfy the color-singlet condition and the Pauli principle. In the following, we describe separately how the color, spin, and isospin wave functions are constructed. 

\subsection{Color wave functions}

The color-singlet condition requires the four-light-quark subsystem to
transform as a color triplet, which combines with the color antitriplet
of the heavy antiquark into an overall singlet: 
\begin{equation}
\mathbf{3}_c\otimes\bar{\mathbf{3}}_c
 =\mathbf{1}_c\oplus\mathbf{8}_c .
\label{eq:color_3x3bar}
\end{equation}
The color triplet of the four light quarks corresponds to the
$[211]_c$ representation of the permutation group $S_4$, whose three
standard Young tableaux are
\begin{equation*}
\begin{array}{ccc}
\begin{array}{c}
  \begin{ytableau} 1 & 2 \\ 3 \\ 4 \end{ytableau} \\[1mm]
  \phi^{c}_{\lambda}
\end{array}
&
\begin{array}{c}
  \begin{ytableau} 1 & 3 \\ 2 \\ 4 \end{ytableau} \\[1mm]
  \phi^{c}_{\rho}
\end{array}
&
\begin{array}{c}
  \begin{ytableau} 1 & 4 \\ 2 \\ 3 \end{ytableau} \\[1mm]
  \phi^{c}_{\eta}
\end{array}
\end{array}
\end{equation*}

Each Young tableau specifies a sequential coupling of the four light quarks.
Reading it from the entries $1,2$ to $1,2,3$ and then to $1,2,3,4$
gives the color representation at each step. The three coupling paths are
\begin{equation*}
\begin{aligned}
\phi^c_{\lambda}
  &= \bigl[\bigl[(q_1q_2)_{6_c}\,q_3\bigr]_{8_c}\,q_4\bigr]_{3_c},\\
\phi^c_{\rho}
  &= \bigl[\bigl[(q_1q_2)_{\bar{3}_c}\,q_3\bigr]_{8_c}\,q_4\bigr]_{3_c},\\
\phi^c_{\eta}
  &= \bigl[\bigl[(q_1q_2)_{\bar{3}_c}\,q_3\bigr]_{1_c}\,q_4\bigr]_{3_c}.
\end{aligned}
\end{equation*}
The subscripts label the color representations of the two-, three-,
and four-quark subsystems, respectively. The red components of these
normalized color triplets are

\begin{subequations}\label{eq:phi_color}
\begin{align}
\phi^{c,r}_{\lambda}
={}&\frac{1}{4}\Bigl(
2\ket{rrgb}-2\ket{rrbg}-\ket{grrb}-\ket{rgrb}
\nonumber\\
&-\ket{brgr}-\ket{rbgr}+\ket{brrg}+\ket{grbr}
\nonumber\\
&+\ket{rbrg}+\ket{rgbr}\Bigr),
\label{eq:phi_lambda}\\[2pt]
\phi^{c,r}_{\rho}
={}&\frac{1}{4\sqrt{3}}\Bigl(
3\ket{rgrb}-3\ket{grrb}+3\ket{brrg}-3\ket{rbrg}
\nonumber\\
&+2\ket{gbrr}-2\ket{bgrr}-\ket{brgr}+\ket{rbgr}
\nonumber\\
&+\ket{grbr}-\ket{rgbr}\Bigr),
\label{eq:phi_rho}\\[2pt]
\phi^{c,r}_{\eta}
={}&\frac{1}{\sqrt{6}}\Bigl(
\ket{brgr}+\ket{rgbr}+\ket{gbrr}
\nonumber\\
&-\ket{rbgr}-\ket{grbr}-\ket{bgrr}\Bigr).
\label{eq:phi_eta}
\end{align}
\end{subequations}
The other two components $\phi^{c,g}_{\alpha}$ and $\phi^{c,b}_{\alpha}$
are generated from Eqs.~\eqref{eq:phi_lambda}--\eqref{eq:phi_eta} by
cyclic permutations of the color labels.

The three normalized color-singlet wave functions of the pentaquark
system are then
\begin{equation}
C_\alpha
=\frac{1}{\sqrt{3}}\Bigl(
\phi^{c,r}_{\alpha}\ket{\bar{r}}
+\phi^{c,g}_{\alpha}\ket{\bar{g}}
+\phi^{c,b}_{\alpha}\ket{\bar{b}}\Bigr),
\label{eq:five_color}
\end{equation}
with $\alpha=\lambda,\rho,\eta$. In the following we abbreviate
$C_\alpha\equiv\ket{C_\alpha}$; these states satisfy
$\braket{C_\alpha}{C_\beta}=\delta_{\alpha\beta}$.

\subsection{Spin wave functions}

The total spin of the pentaquark system can take the values $J=5/2$, $3/2$, and $1/2$,
corresponding to the Young representations $[5]$, $[41]$, and $[32]$,
respectively. The corresponding Young--Yamanouchi bases are displayed
below.

For $J=5/2$ there is a single basis state,
\begin{equation*}
\begin{array}{c}
  \begin{ytableau} 1 & 2 & 3 & 4 & 5 \end{ytableau} \\[1mm]
  \chi_1
\end{array}
\end{equation*}
for $J=3/2$ there are four,
\begin{equation*}
\begin{array}{cc}
\begin{array}{c}
  \begin{ytableau} 1 & 2 & 3 & 4 \\ 5 \end{ytableau} \\[1mm] \chi_2
\end{array}
&
\begin{array}{c}
  \begin{ytableau} 1 & 2 & 3 & 5 \\ 4 \end{ytableau} \\[1mm] \chi_3
\end{array}
\\[3mm]
\begin{array}{c}
  \begin{ytableau} 1 & 2 & 4 & 5 \\ 3 \end{ytableau} \\[1mm] \chi_4
\end{array}
&
\begin{array}{c}
  \begin{ytableau} 1 & 3 & 4 & 5 \\ 2 \end{ytableau} \\[1mm] \chi_5
\end{array}
\end{array}
\end{equation*}
and for $J=1/2$ there are five,
\begin{equation*}
\begin{array}{ccc}
\begin{array}{c}
  \begin{ytableau} 1 & 2 & 3 \\ 4 & 5 \end{ytableau} \\[1mm] \chi_6
\end{array}
&
\begin{array}{c}
  \begin{ytableau} 1 & 2 & 4 \\ 3 & 5 \end{ytableau} \\[1mm] \chi_7
\end{array}
&
\begin{array}{c}
  \begin{ytableau} 1 & 3 & 4 \\ 2 & 5 \end{ytableau} \\[1mm] \chi_8
\end{array}
\\[3mm]
\begin{array}{c}
  \begin{ytableau} 1 & 2 & 5 \\ 3 & 4 \end{ytableau} \\[1mm] \chi_9
\end{array}
&
\begin{array}{c}
  \begin{ytableau} 1 & 3 & 5 \\ 2 & 4 \end{ytableau} \\[1mm] \chi_{10}
\end{array}
&
\end{array}
\end{equation*}

We use the same coupling order as in the color sector. In the notation below,
the coupling subscripts give $S_{12}$, $S_{123}$, and $S_4$ in order,
and the superscripts on $\xi$ give $(S_4,M_4)$. The six four-quark
basis states with $M_4=S_4$ are
\begin{equation*}
\begin{aligned}
\xi^{(2,2)}
  &= \bigl[\bigl[(q_1q_2)_1\,q_3\bigr]_{3/2}\,q_4\bigr]_2,\\
\xi^{(1,1)}_1
  &= \bigl[\bigl[(q_1q_2)_1\,q_3\bigr]_{3/2}\,q_4\bigr]_1,\\
\xi^{(1,1)}_2
  &= \bigl[\bigl[(q_1q_2)_1\,q_3\bigr]_{1/2}\,q_4\bigr]_1,\\
\xi^{(1,1)}_3
  &= \bigl[\bigl[(q_1q_2)_0\,q_3\bigr]_{1/2}\,q_4\bigr]_1,\\
\xi^{(0,0)}_1
  &= \bigl[\bigl[(q_1q_2)_1\,q_3\bigr]_{1/2}\,q_4\bigr]_0,\\
\xi^{(0,0)}_2
  &= \bigl[\bigl[(q_1q_2)_0\,q_3\bigr]_{1/2}\,q_4\bigr]_0.
\end{aligned}
\end{equation*}
The coupling brackets use Condon--Shortley Clebsch--Gordan
coefficients. 

For $S_4=2$, the highest-weight state is
\begin{equation}
\xi^{(2,2)}=\ket{\uparrow\uparrow\uparrow\uparrow}.
\label{eq:xi22}
\end{equation}
For $S_4=1$ the three independent functions with $M_4=1$ are
\begin{subequations}\label{eq:xi1}
\begin{align}
\xi^{(1,1)}_{1}
={}&\frac{1}{2\sqrt{3}}\Bigl(
\ket{\downarrow\uparrow\uparrow\uparrow}
+\ket{\uparrow\downarrow\uparrow\uparrow}
+\ket{\uparrow\uparrow\downarrow\uparrow}
\nonumber\\
&-3\ket{\uparrow\uparrow\uparrow\downarrow}\Bigr),
\label{eq:xi11_1}\\[2pt]
\xi^{(1,1)}_{2}
={}&\frac{1}{\sqrt{6}}\Bigl(
\ket{\downarrow\uparrow\uparrow\uparrow}
+\ket{\uparrow\downarrow\uparrow\uparrow}
-2\ket{\uparrow\uparrow\downarrow\uparrow}\Bigr),
\label{eq:xi11_2}\\[2pt]
\xi^{(1,1)}_{3}
={}&\frac{1}{\sqrt{2}}\Bigl(
\ket{\downarrow\uparrow\uparrow\uparrow}
-\ket{\uparrow\downarrow\uparrow\uparrow}\Bigr),
\label{eq:xi11_3}
\end{align}
\end{subequations}
and for $S_4=0$ the two independent functions are
\begin{subequations}\label{eq:xi0}
\begin{align}
\xi^{(0,0)}_{1}
={}&\frac{1}{2\sqrt{3}}\Bigl(
2\ket{\uparrow\uparrow\downarrow\downarrow}
+2\ket{\downarrow\downarrow\uparrow\uparrow}
\nonumber\\
&-\ket{\uparrow\downarrow\uparrow\downarrow}
-\ket{\uparrow\downarrow\downarrow\uparrow}
-\ket{\downarrow\uparrow\uparrow\downarrow}
-\ket{\downarrow\uparrow\downarrow\uparrow}\Bigr),
\label{eq:xi00_1}\\[2pt]
\xi^{(0,0)}_{2}
={}&\frac{1}{2}\Bigl(
\ket{\uparrow\downarrow\uparrow\downarrow}
-\ket{\uparrow\downarrow\downarrow\uparrow}
\nonumber\\
&-\ket{\downarrow\uparrow\uparrow\downarrow}
+\ket{\downarrow\uparrow\downarrow\uparrow}\Bigr).
\label{eq:xi00_2}
\end{align}
\end{subequations}
The remaining spin projections follow from the lowering operator
$S_-=\sum_{i=1}^{4}s_{i,-}$,
\begin{equation}
\xi^{(2,1)}=\frac{1}{2}S_-\xi^{(2,2)},
\qquad
\xi^{(1,0)}_{\alpha}=\frac{1}{\sqrt{2}}S_-\xi^{(1,1)}_{\alpha}.
\label{eq:lowering}
\end{equation}

Finally, the four-light-quark spin is coupled to the spin $s_5=1/2$ of
the heavy antiquark, which yields ten normalized pentaquark spin wave
functions
\begin{subequations}\label{eq:chi_all}
\begin{align}
\chi_1&=\xi^{(2,2)}\ket{\uparrow}_5,
\label{eq:chi1}\\[2pt]
\chi_2&=\frac{2}{\sqrt{5}}\,\xi^{(2,2)}\ket{\downarrow}_5
       -\frac{1}{\sqrt{5}}\,\xi^{(2,1)}\ket{\uparrow}_5,
\label{eq:chi2}\\[2pt]
\chi_3&=\xi^{(1,1)}_{1}\ket{\uparrow}_5,
\label{eq:chi3}\\[2pt]
\chi_4&=\xi^{(1,1)}_{2}\ket{\uparrow}_5,
\label{eq:chi4}\\[2pt]
\chi_5&=\xi^{(1,1)}_{3}\ket{\uparrow}_5,
\label{eq:chi5}\\[2pt]
\chi_6&=\frac{1}{\sqrt{3}}\,\xi^{(1,0)}_{1}\ket{\uparrow}_5
       -\sqrt{\frac{2}{3}}\,\xi^{(1,1)}_{1}\ket{\downarrow}_5,
\label{eq:chi6}\\[2pt]
\chi_7&=\frac{1}{\sqrt{3}}\,\xi^{(1,0)}_{2}\ket{\uparrow}_5
       -\sqrt{\frac{2}{3}}\,\xi^{(1,1)}_{2}\ket{\downarrow}_5,
\label{eq:chi7}\\[2pt]
\chi_8&=\frac{1}{\sqrt{3}}\,\xi^{(1,0)}_{3}\ket{\uparrow}_5
       -\sqrt{\frac{2}{3}}\,\xi^{(1,1)}_{3}\ket{\downarrow}_5,
\label{eq:chi8}\\[2pt]
\chi_9&=\xi^{(0,0)}_{1}\ket{\uparrow}_5,
\label{eq:chi9}\\[2pt]
\chi_{10}&=\xi^{(0,0)}_{2}\ket{\uparrow}_5,
\label{eq:chi10}
\end{align}
\end{subequations}
where the total spin projection has been chosen as $M_J=J$; the
remaining components of each spin multiplet follow from the total
spin-lowering operator.

\subsection{Isospin wave functions}

Since the light quarks $q=u,d$ carry isospin $1/2$ whereas the heavy
antiquark is an isospin singlet, the total isospin of the pentaquark
is determined by the four-light-quark subsystem. The possible values
$I=2,1,0$ correspond to the Young representations $[4]_I$, $[31]_I$,
and $[22]_I$, respectively. The six isospin wave functions $F_i$ are
obtained from the four-light-quark spin functions of
Eqs.~\eqref{eq:xi22}--\eqref{eq:xi00_2} by the replacement
$\uparrow\,\to u$ and $\downarrow\,\to d$, i.e.,
\begin{equation}
\begin{aligned}
F_1&\leftrightarrow\xi^{(2,2)},\\
(F_2,F_3,F_4)&\leftrightarrow
\bigl(\xi^{(1,1)}_{1},\xi^{(1,1)}_{2},\xi^{(1,1)}_{3}\bigr),\\
(F_5,F_6)&\leftrightarrow
\bigl(\xi^{(0,0)}_{1},\xi^{(0,0)}_{2}\bigr),
\end{aligned}
\label{eq:Fmap}
\end{equation}
Each $F_i$ is written at $M_I=I$ and inherits the phase and sequential
coupling path of its spin counterpart, with $(S_{12},S_{123},S_4)$
replaced by $(I_{12},I_{123},I)$.

\subsection{TOTAL INTERNAL WAVE FUNCTIONS}
\label{app:total}

The total internal wave functions are constructed by coupling the
color, spin, and isospin degrees of freedom. Since the spatial wave
functions are fully symmetric under permutations of the four light
quarks, the internal wave functions must satisfy
\begin{equation}
P_{ij}\Phi=-\Phi,\qquad 1\leq i<j\leq4 .
\label{eq:pauli}
\end{equation}
The four-light-quark color triplet belongs to the $[211]_c$
representation of $S_4$; consequently the spin--isospin part must
transform according to the conjugate representation $[31]_{SI}$, such
that
\begin{equation}
[211]_c\otimes[31]_{SI}\supset[1111].
\label{eq:conjugate}
\end{equation}
This restricts the allowed combinations of the four-light-quark
isospin $I$ and spin $S_4$ to
\begin{equation}
(I,S_4)=\{(0,1),(1,0),(1,1),(1,2),(2,1)\}.
\label{eq:allowed_IS}
\end{equation}

The antisymmetric wave functions are obtained by combining the
color-singlet states $C_\alpha$, the spin functions $\chi_i$, and the
isospin functions $F_i$ with the appropriate $S_4$ coupling
coefficients.

For $I(J^P)=2(3/2^-)$ we obtain
\begin{equation}
\begin{aligned}
\Phi_{2(3/2^-)}
&=\bigl\{[qqqq]_{3}^{1}[\bar{Q}]_{\bar{3}}^{1/2}\bigr\}_{1}^{3/2}\\
&=\frac{F_1}{\sqrt{3}}\bigl(
C_\lambda\chi_5-C_\rho\chi_4+C_\eta\chi_3\bigr),
\end{aligned}
\label{eq:total_23}
\end{equation}
and for $I(J^P)=2(1/2^-)$
\begin{equation}
\begin{aligned}
\Phi_{2(1/2^-)}
&=\bigl\{[qqqq]_{3}^{1}[\bar{Q}]_{\bar{3}}^{1/2}\bigr\}_{1}^{1/2}\\
&=\frac{F_1}{\sqrt{3}}\bigl(
C_\lambda\chi_8-C_\rho\chi_7+C_\eta\chi_6\bigr).
\end{aligned}
\label{eq:total_21}
\end{equation}
For $I(J^P)=1(5/2^-)$ the wave function reads
\begin{equation}
\begin{aligned}
\Phi_{1(5/2^-)}
&=\bigl\{[qqqq]_{3}^{2}[\bar{Q}]_{\bar{3}}^{1/2}\bigr\}_{1}^{5/2}\\
&=\frac{\chi_1}{\sqrt{3}}\bigl(
C_\lambda F_4-C_\rho F_3+C_\eta F_2\bigr).
\end{aligned}
\label{eq:total_15}
\end{equation}
For $I(J^P)=1(3/2^-)$, two independent configurations are allowed,
corresponding to $S_4=2$ and $S_4=1$. For $S_4=2$ we obtain
\begin{equation}
\begin{aligned}
\Phi^{(2)}_{1(3/2^-)}
&=\bigl\{[qqqq]_{3}^{2}[\bar{Q}]_{\bar{3}}^{1/2}\bigr\}_{1}^{3/2}\\
&=\frac{\chi_2}{\sqrt{3}}\bigl(
C_\lambda F_4-C_\rho F_3+C_\eta F_2\bigr),
\end{aligned}
\label{eq:total_13_s2}
\end{equation}
whereas for $S_4=1$
\begin{equation}
\begin{aligned}
\Phi^{(1)}_{1(3/2^-)}
&=\bigl\{[qqqq]_{3}^{1}[\bar{Q}]_{\bar{3}}^{1/2}\bigr\}_{1}^{3/2}\\
&=C_\lambda\Bigl[
\frac{F_2\chi_5+F_4\chi_3}{3\sqrt{2}}
+\frac{F_3\chi_5+F_4\chi_4}{3}\Bigr]
\\
&+C_\rho\Bigl[
-\frac{F_2\chi_4+F_3\chi_3}{3\sqrt{2}}
+\frac{F_3\chi_4-F_4\chi_5}{3}\Bigr]
\\
&+C_\eta\Bigl[
-\frac{\sqrt{2}}{3}F_2\chi_3
+\frac{F_3\chi_4+F_4\chi_5}{3\sqrt{2}}\Bigr].
\end{aligned}
\label{eq:total_13_s1}
\end{equation}
Similarly, for $I(J^P)=1(1/2^-)$ two independent configurations are
allowed, corresponding to $S_4=1$ and $S_4=0$. For $S_4=1$ we have
\begin{equation}
\begin{aligned}
\Phi^{(1)}_{1(1/2^-)}
&=\bigl\{[qqqq]_{3}^{1}[\bar{Q}]_{\bar{3}}^{1/2}\bigr\}_{1}^{1/2}\\
&=C_\lambda\Bigl[
\frac{F_2\chi_8+F_4\chi_6}{3\sqrt{2}}
+\frac{F_3\chi_8+F_4\chi_7}{3}\Bigr]
\\
&+C_\rho\Bigl[
-\frac{F_2\chi_7+F_3\chi_6}{3\sqrt{2}}
+\frac{F_3\chi_7-F_4\chi_8}{3}\Bigr]
\\
&+C_\eta\Bigl[
-\frac{\sqrt{2}}{3}F_2\chi_6
+\frac{F_3\chi_7+F_4\chi_8}{3\sqrt{2}}\Bigr],
\end{aligned}
\label{eq:total_11_s1}
\end{equation}
and for $S_4=0$
\begin{equation}
\begin{aligned}
\Phi^{(0)}_{1(1/2^-)}
&=\bigl\{[qqqq]_{3}^{0}[\bar{Q}]_{\bar{3}}^{1/2}\bigr\}_{1}^{1/2}\\
&=C_\lambda\Bigl[
-\frac{F_4\chi_9}{2\sqrt{3}}
+\frac{F_2\chi_{10}}{\sqrt{6}}
-\frac{F_3\chi_{10}}{2\sqrt{3}}\Bigr]
\\
&+C_\rho\Bigl[
-\frac{F_2\chi_9}{\sqrt{6}}
-\frac{F_3\chi_9}{2\sqrt{3}}
+\frac{F_4\chi_{10}}{2\sqrt{3}}\Bigr]
\\
&+\frac{C_\eta}{\sqrt{6}}\Bigl(
F_3\chi_9+F_4\chi_{10}\Bigr).
\end{aligned}
\label{eq:total_11_s0}
\end{equation}
For $I(J^P)=0(3/2^-)$ only the $S_4=1$ configuration is allowed, and
the corresponding wave function is
\begin{equation}
\begin{aligned}
\Phi_{0(3/2^-)}
&=\bigl\{[qqqq]_{3}^{1}[\bar{Q}]_{\bar{3}}^{1/2}\bigr\}_{1}^{3/2}\\
&=C_\lambda\Bigl[
\frac{F_6\chi_3}{\sqrt{6}}
-\frac{F_6\chi_4+F_5\chi_5}{2\sqrt{3}}\Bigr]
\\
&+C_\rho\Bigl[
-\frac{F_5\chi_3}{\sqrt{6}}
-\frac{F_5\chi_4-F_6\chi_5}{2\sqrt{3}}\Bigr]
\\
&+\frac{C_\eta}{\sqrt{6}}\Bigl(
F_5\chi_4+F_6\chi_5\Bigr).
\end{aligned}
\label{eq:total_03}
\end{equation}

Finally, for $I(J^P)=0(1/2^-)$ we obtain that 
\begin{equation}
\begin{aligned}
\Phi_{0(1/2^-)}
&=\bigl\{[qqqq]_{3}^{1}[\bar{Q}]_{\bar{3}}^{1/2}\bigr\}_{1}^{1/2}\\
&=C_\lambda\Bigl[
\frac{F_6\chi_6}{\sqrt{6}}
-\frac{F_6\chi_7+F_5\chi_8}{2\sqrt{3}}\Bigr]
\\
&+C_\rho\Bigl[
-\frac{F_5\chi_6}{\sqrt{6}}
-\frac{F_5\chi_7-F_6\chi_8}{2\sqrt{3}}\Bigr]
\\
&+\frac{C_\eta}{\sqrt{6}}\Bigl(
F_5\chi_7+F_6\chi_8\Bigr).
\end{aligned}
\label{eq:total_01}
\end{equation}

The nine internal wave functions constructed above correspond to the
configurations listed in Tables~\ref{tab:mass_qqqqc} and~\ref{tab:mass_qqqqb}.
Each internal wave function $\Phi_a$ is a color singlet and is
antisymmetric under exchange of any two light quarks. The corresponding
trial wave function $\Psi_a=\psi_a\Phi_a$ retains this antisymmetry because
the spatial factor $\psi_a$ is symmetric under the same exchanges.
For each configuration, $\psi_a$ is optimized independently using the
variational method described in Sec.~\ref{sec:2}.

\clearpage

\bibliography{ref}

\end{document}